\documentclass[journal]{IEEEtran}
\usepackage[T1]{fontenc}
\usepackage{amsmath,amssymb,graphicx,booktabs,array}
\usepackage{cite}
\usepackage{url}
\usepackage[caption=false,font=footnotesize]{subfig}

\usepackage{xcolor}
\graphicspath{{figures/}}
\newcommand{\nGreWinSec}{25.4}
\newcommand{\nGreScanSec}{27}
\newcommand{\nBZero}{2.89}
\newcommand{\nFZeroMHz}{123.25}
\newcommand{\nGammaBar}{42.577}
\newcommand{\nTempMin}{36.8}
\newcommand{\nTempMax}{44.9}
\newcommand{\nTempSpan}{8.1}
\newcommand{\nCoolMin}{65}
\newcommand{\nTempStep}{0.80}
\newcommand{\nNumTp}{9}
\newcommand{\nNumTpWord}{nine}
\newcommand{\nNumTrainWord}{eight}
\newcommand{\nNumPredRoi}{36}

\newcommand{\nBaFirstTp}{3}
\newcommand{\nBaLastTp}{9}
\newcommand{\nNumPairs}{1680}
\newcommand{\nNumBoxVox}{240}
\newcommand{\nTpCmp}{3}

\newcommand{\nGapOneSec}{302}
\newcommand{\nGapOneMin}{5.0}
\newcommand{\nGapOtherMinSec}{33}
\newcommand{\nGapOtherMaxSec}{36}
\newcommand{\nWinRangeMax}{0.20}

\newcommand{\nFitMedian}{7.9}
\newcommand{\nFitMin}{6.8}
\newcommand{\nFitMax}{14.1}
\newcommand{\nAlphaGreI}{0.926}
\newcommand{\nSlopePfaSosI}{0.415}
\newcommand{\nSlopeFullSosI}{0.346}
\newcommand{\nSlopePfaMipI}{0.403}
\newcommand{\nSlopeFullMipI}{0.334}
\newcommand{\nRmseGreI}{0.14}

\newcommand{\nRmsePfaSosI}{0.68}

\newcommand{\nRmseFullSosI}{0.41}

\newcommand{\nRmsePfaMipI}{0.77}

\newcommand{\nRmseFullMipI}{0.44}

\newcommand{\nAlphaGreII}{2.116}
\newcommand{\nSlopePfaSosII}{0.415}
\newcommand{\nSlopeFullSosII}{0.412}
\newcommand{\nSlopePfaMipII}{0.273}
\newcommand{\nSlopeFullMipII}{0.539}
\newcommand{\nRmseGreII}{6.55}

\newcommand{\nRmsePfaSosII}{0.45}

\newcommand{\nRmseFullSosII}{0.99}

\newcommand{\nRmsePfaMipII}{1.15}

\newcommand{\nRmseFullMipII}{0.64}

\newcommand{\nAlphaGreIII}{1.078}
\newcommand{\nSlopePfaSosIII}{0.496}
\newcommand{\nSlopeFullSosIII}{0.410}
\newcommand{\nSlopePfaMipIII}{0.643}
\newcommand{\nSlopeFullMipIII}{0.431}
\newcommand{\nRmseGreIII}{2.33}

\newcommand{\nRmsePfaSosIII}{0.79}

\newcommand{\nRmseFullSosIII}{0.69}

\newcommand{\nRmsePfaMipIII}{0.63}

\newcommand{\nRmseFullMipIII}{0.62}

\newcommand{\nAlphaGreIV}{0.919}
\newcommand{\nSlopePfaSosIV}{0.457}
\newcommand{\nSlopeFullSosIV}{0.359}
\newcommand{\nSlopePfaMipIV}{0.447}
\newcommand{\nSlopeFullMipIV}{0.340}
\newcommand{\nRmseGreIV}{0.13}

\newcommand{\nRmsePfaSosIV}{0.59}

\newcommand{\nRmseFullSosIV}{0.37}

\newcommand{\nRmsePfaMipIV}{0.70}

\newcommand{\nRmseFullMipIV}{0.43}

\newcommand{\nAlphaGreRemoteTwo}{0.92}

\newcommand{\nRmsOverallPfaSos}{0.64}
\newcommand{\nRmsOverallFullSos}{0.66}
\newcommand{\nRmsOverallPfaMip}{0.84}
\newcommand{\nRmsOverallFullMip}{0.54}

\newcommand{\nRmsOverallCommonPfaSos}{0.66}

\newcommand{\nRmsOverallCommonFullSos}{0.66}

\newcommand{\nRmsOverallCommonPfaMip}{1.04}

\newcommand{\nRmsOverallCommonFullMip}{0.71}
\newcommand{\nRmsBootGreRemote}{0.14}
\newcommand{\nRmsBootLoGreRemote}{0.10}
\newcommand{\nRmsBootHiGreRemote}{0.17}
\newcommand{\nRmsBootGreNear}{4.92}
\newcommand{\nRmsBootLoGreNear}{1.23}
\newcommand{\nRmsBootHiGreNear}{8.24}

\newcommand{\nRmsBootLoPfaSos}{0.44}
\newcommand{\nRmsBootHiPfaSos}{0.85}

\newcommand{\nRmsBootLoFullSos}{0.47}
\newcommand{\nRmsBootHiFullSos}{0.85}

\newcommand{\nSdFitSosMin}{0.29}
\newcommand{\nSdFitSosMax}{0.71}

\newcommand{\nCoolRate}{0.12}
\newcommand{\nCoolFiveMin}{0.6}

\newcommand{\nRmseMinSos}{0.37}
\newcommand{\nRmseMaxSos}{0.99}
\newcommand{\nRmseMinMip}{0.43}
\newcommand{\nRmseMaxMip}{1.15}
\newcommand{\nRmseGreRemoteMin}{0.13}
\newcommand{\nRmseGreRemoteMax}{0.14}
\newcommand{\nRmseGreNearMin}{2.33}
\newcommand{\nRmseGreNearMax}{6.55}
\newcommand{\nCvPfaSos}{8.7}
\newcommand{\nCvFullSos}{9.0}
\newcommand{\nCvPfaMip}{34.8}
\newcommand{\nCvFullMip}{23.4}

\newcommand{\nPairDiff}{0.063}
\newcommand{\nPairDiffLo}{-0.022}
\newcommand{\nPairDiffHi}{0.144}
\newcommand{\nPoolPfaSos}{0.4472}

\newcommand{\nPoolLoPfaSos}{0.3716}
\newcommand{\nPoolHiPfaSos}{0.5112}
\newcommand{\nRelHwPfaSos}{15.61}

\newcommand{\nUncEightPfaSos}{1.25}
\newcommand{\nPoolFullSos}{0.3838}

\newcommand{\nPoolLoFullSos}{0.3102}
\newcommand{\nPoolHiFullSos}{0.4265}
\newcommand{\nRelHwFullSos}{15.16}

\newcommand{\nUncEightFullSos}{1.21}
\newcommand{\nBaLoaPfa}{1.48}

\newcommand{\nBaLoaFull}{1.67}

\newcommand{\nBaBiasMin}{-1.10}
\newcommand{\nBaBiasMax}{+0.89}
\newcommand{\nDemPfa}{0.88}
\newcommand{\nDemLoPfa}{0.62}
\newcommand{\nDemHiPfa}{1.32}

\newcommand{\nDemFull}{0.70}
\newcommand{\nDemLoFull}{0.33}
\newcommand{\nDemHiFull}{1.05}

\newcommand{\nRmsNearNoTwoPfaSos}{0.69}

\newcommand{\nRmsNearNoTwoFullSos}{0.82}

\newcommand{\nFarCalLastTp}{5}
\newcommand{\nFarTestFirstTp}{6}
\newcommand{\nFarRmsePfaFwdII}{0.86}
\newcommand{\nFarRmsePfaFwdIII}{0.63}

\newcommand{\nFarRmseFullFwdII}{0.94}
\newcommand{\nFarRmseFullFwdIII}{0.84}

\newcommand{\nFarGreRmseII}{2.02}
\newcommand{\nFarGreRmseIII}{1.05}
\newcommand{\nFarSensMinPfa}{0.45}
\newcommand{\nFarSensMaxPfa}{1.06}
\newcommand{\nFarSensMinFull}{1.05}
\newcommand{\nFarSensMaxFull}{1.76}

\newcommand{\nPrecSd}{0.31}

\newcommand{\nNbrNumComb}{6561}

\newcommand{\nNbrRmsMedPfaSos}{0.68}

\newcommand{\nNbrRmsMedFullSos}{0.75}

\newcommand{\nNbrSosLtMipPfa}{96}
\newcommand{\nNbrSosLtMipFull}{91}

\newcommand{\nSnrPfaSos}{368}
\newcommand{\nSnrFullSos}{542}
\newcommand{\nSnrPfaMip}{356}
\newcommand{\nSnrFullMip}{528}

\newcommand{\nSnrTp}{3}

\newcommand{\nGreResSdTpTwo}{3.3}

\newcommand{\nGreResSdOthersMin}{0.7}
\newcommand{\nGreResSdOthersMax}{1.9}

\newcommand{\nGreSensRmseII}{1.77}

\newcommand{\nGreSensRmseIII}{1.39}

\newcommand{\nGreSensRmseNearMin}{1.39}
\newcommand{\nGreSensRmseNearMax}{1.77}

\newcommand{\nRoiDistPfaI}{15}
\newcommand{\nRoiDistPfaII}{11}
\newcommand{\nRoiDistPfaIII}{9}
\newcommand{\nRoiDistPfaIV}{23}
\newcommand{\nRoiDistFullI}{18}
\newcommand{\nRoiDistFullII}{11}
\newcommand{\nRoiDistFullIII}{11}
\newcommand{\nRoiDistFullIV}{20}
\newcommand{\nRoiDistGreI}{16}
\newcommand{\nRoiDistGreII}{8}
\newcommand{\nRoiDistGreIII}{10}
\newcommand{\nRoiDistGreIV}{22}
\newcommand{\nRoiDistAllMin}{8}
\newcommand{\nRoiDistAllMax}{23}
\newcommand{\nRoiOffsetPfaFull}{2.6}
\newcommand{\nRoiGapGreMin}{1.3}
\newcommand{\nRoiGapGreMax}{4.7}

\newcommand{\nGreAtTwoMagMin}{0.06}
\newcommand{\nGreAtTwoMagMax}{0.28}

\begin{document}
\bstctlcite{IEEEexample:BSTcontrol}

\title{$T_2$-Sensitive Multispectral Magnetic Resonance Thermometry Near a Titanium Implant with Sub-Minute View-Sharing Acquisition: A Phantom Feasibility Study}

\author{Shiao~Li,
        Fei~Wang,
        and~Song~Gao%
\thanks{S. Li and S. Gao are with the Institute of Medical Technology, Peking University Health Science Center, 38 Xueyuan Road, Haidian District, Beijing 100191, China (corresponding author: Song Gao, e-mail: gaoss@pku.edu.cn).}%
\thanks{F. Wang is with the Key Laboratory of Carcinogenesis and Translational Research, Department of Radiation Oncology, Beijing Cancer Hospital, Beijing 100142, China.}}

\markboth{Preprint}%
{Li \MakeLowercase{\textit{et al.}}: $T_2$-Sensitive Multispectral Magnetic Resonance Thermometry Near a Titanium Implant}

\maketitle

\begin{abstract}
\textit{Objective:} To develop sub-minute, $T_2$-sensitive multispectral magnetic resonance thermometry near titanium implants using view sharing.
\textit{Methods:} At 3 T, a titanium-rod agar phantom with four fluoroptic probes was imaged at \nNumTpWord{} cooling time points over $\nTempMin{}$--$\nTempMax{}\,^\circ\mathrm{C}$. Two-dimensional view-sharing multispectral imaging acquired 12 frequency bins to recover signal near metal, each with a multi-echo turbo spin echo train whose echo images shared peripheral k-space lines. Apparent $T_2$ was fitted from three echoes; bins were combined by maximum intensity projection (MIP) or sum of squares (SOS). Full sampling (Full) and partial-Fourier acquisition (PFA) were compared with gradient-echo proton resonance frequency (PRF) thermometry. Probe-based calibration fitted each probe-adjacent region (\nRoiDistAllMin{}--\nRoiDistAllMax{} mm from the rod) to its probe. In PRF-based calibration, a coefficient fitted against PRF in two remote regions predicted later near-rod temperature changes.
\textit{Results:} Acquisition took 35 s (PFA) and 55 s (Full) versus \nGreScanSec{} s (PRF). Between-region coefficients of variation of calibration slopes were \nCvPfaSos{}\% (PFA) and \nCvFullSos{}\% (Full) for SOS versus \nCvPfaMip{}\% and \nCvFullMip{}\% for MIP. Per-region cross-validated root-mean-square error (RMSE) was $\nRmseMinSos{}$--$\nRmseMaxSos{}\,^\circ\mathrm{C}$ for SOS and $\nRmseMinMip{}$--$\nRmseMaxMip{}\,^\circ\mathrm{C}$ for MIP. PRF RMSE was $\nRmseGreRemoteMin{}$--$\nRmseGreRemoteMax{}\,^\circ\mathrm{C}$ remotely but $\nRmseGreNearMin{}$--$\nRmseGreNearMax{}\,^\circ\mathrm{C}$ near the rod ($\nGreSensRmseNearMin{}$--$\nGreSensRmseNearMax{}\,^\circ\mathrm{C}$ excluding one outlying scan). PRF-based calibration gave near-rod SOS RMSE of $\nFarRmsePfaFwdIII{}$--$\nFarRmsePfaFwdII{}$ (PFA) and $\nFarRmseFullFwdIII{}$--$\nFarRmseFullFwdII{}\,^\circ\mathrm{C}$ (Full).
\textit{Conclusion:} The method enabled $T_2$-sensitive multispectral temperature estimation from sub-minute acquisitions in a titanium-rod phantom.
\textit{Significance:} This suggests a route to thermometry near titanium implants when PRF is degraded; tissue and other metals remain untested.
\end{abstract}


\section{Introduction}

\IEEEPARstart{M}{agnetic} resonance (MR) thermometry can map temperature changes noninvasively inside the body. It is used to monitor thermal therapies, such as hyperthermia \cite{adibzadeh_systematic_2020,sumser_dualfunction_2021}, high-intensity focused ultrasound \cite{blackwell_proton_2022,kokuryo_recent_2020,enholm_improved_2010} and laser-induced thermal therapy \cite{singh_preclinical_2024,blackwell_proton_2022}. It is also used to assess radiofrequency (RF)-induced heating of metallic implants during MR imaging (MRI): spinal stimulators and pacemakers can heat during MRI \cite{vasquez_evaluation_2020,chou_rf_1997,mattei_numerical_2010}, and MR thermometry has been used to study heating of deep brain stimulation electrodes \cite{zhang_investigation_2021}. In both uses, however, metal-induced susceptibility effects cause signal loss and distortion that degrade thermometry exactly where it is needed. In thermal therapy, for example, this limitation may exclude patients with metallic devices, including those with bone metastases stabilized by metallic hardware, from MR-guided focused ultrasound \cite{weber_mr_2017}.

The proton resonance frequency (PRF) method is widely used for MR thermometry because of its excellent linear temperature dependence and near independence from tissue type in aqueous tissues \cite{blackwell_proton_2022}. However, its accuracy is degraded near metallic implants and in adipose tissue. To improve temperature mapping near metallic ablation probes, a dual-echo Z-shimmed PRF method was introduced \cite{zhang_dual-echo_2017}. However, its optimal sequence parameters depend on the probe and slice orientation relative to the main magnetic field $B_0$. Zhang et al. defined the PRF artifact region with a phase-difference threshold, which retained some voxels inside the artifact near its boundary, and fitted the remaining PRF temperatures to electrothermal simulations to estimate electrode-surface heating \cite{zhang_investigation_2021}. Inverse and patient-specific bioheat models can estimate temperatures that MR thermometry does not observe directly \cite{dantas2026inverse,fuentes_adaptive_2010}, but their results depend on model assumptions.

Relaxation-based thermometry provides an alternative because both $T_1$ and $T_2$ vary with temperature. $T_2$-based thermometry, which is often based on turbo spin echo (TSE) sequences, has been demonstrated in adipose tissue \cite{baron_vivo_2014,ozhinsky_t2-based_2015,baron_t1_2015}. However, spin-echo-based images exhibit through-slice distortion near metallic devices \cite{hargreaves_2d_2018}, and metal implants degrade the accuracy of quantitative relaxometry \cite{luo_influence_2025}. The utility of relaxation-based methods near metal also depends on acquisition time. Kim and Oh evaluated dual-echo variable-flip-angle $T_1$ mapping near metal in phantom and ex vivo muscle and reported lower errors than PRF thermometry in their experiments. Their workflow used multi-flip-angle magnitude acquisitions, transmit RF field ($B_1^+$) shimming and bias-field correction \cite{kim_variable_2025}. Multispectral imaging (MSI) extends relaxation-based thermometry into strongly off-resonant regions by acquiring multiple frequency bins with spin-echo-based readouts. Inversion-recovery-prepared two-dimensional MSI (2DMSI) enabled quantitative $T_1$ thermometry near metal but required approximately 5 min per $T_1$ map, which its authors considered limiting for most clinical applications \cite{weber_mr_2017}; such long scans may delay temperature feedback and introduce motion artifacts. A later rapid 2DMSI implementation achieved 6 s per frame by measuring temperature-dependent signal changes dominated by $T_1$ weighting in aqueous tissue \cite{weber_mri_2018}. Multispectral $T_2$ mapping near metal has also been demonstrated for tissue characterization \cite{bhave_3d_t2_2019} but, to our knowledge, not as a temperature-mapping method.

We propose two-dimensional view-sharing multispectral imaging (2DVSMSI) for $T_2$-sensitive temperature estimation near metal from sub-minute acquisitions, combining view sharing with optional partial-Fourier acquisition (PFA); to our knowledge, this combination has not been reported. In a phantom, we compared a fully sampled variant (2DVSMSI-Full) and a PFA variant (2DVSMSI-PFA) and evaluated maximum intensity projection (MIP) and sum-of-squares (SOS) spectral-bin combination. The primary outcome was within-series leave-one-out cross-validation (LOOCV) root-mean-square error (RMSE) relative to fluoroptic probe measurements in four probe-adjacent regions; PRF thermometry with a gradient-echo (GRE) sequence was a secondary comparator.

\section{Methods}
\label{method}

\subsection{Phantom and Experimental Setup}

\begin{figure}[!t]
\centering
\includegraphics[width=0.62\linewidth]{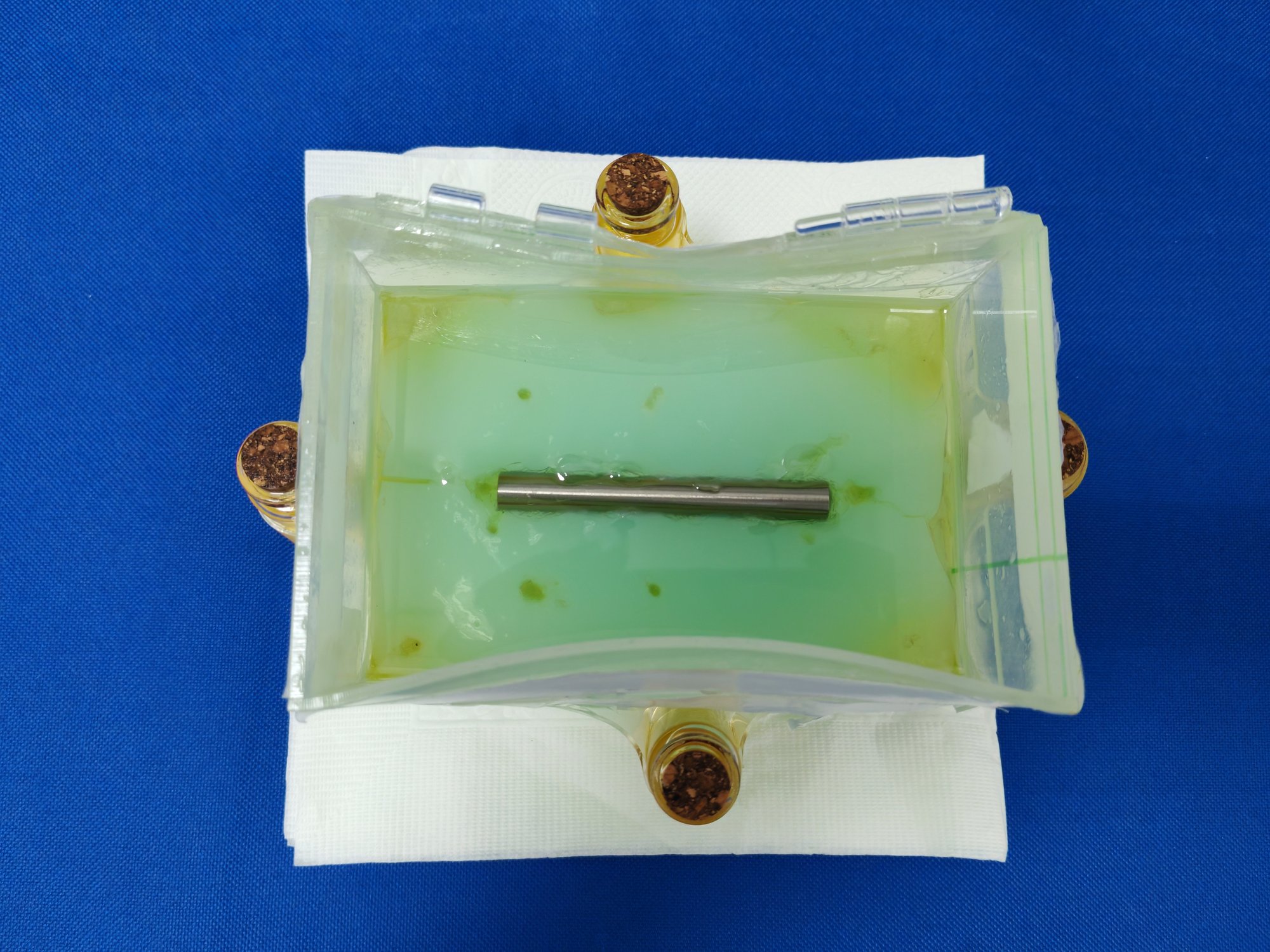}
\caption{Phantom setup for the MR thermometry feasibility experiment. The PMMA container was filled with agar gel, and a titanium rod was completely embedded in the phantom. Four oil-filled bottles provided background $B_0$ drift references for GRE. Although the photograph shows them surrounding the container, they were positioned on two sides of the phantom during scanning to fit within the head--neck coil.}
\label{tphantom}
\end{figure}

A single agar phantom containing one titanium rod was used in this proof-of-concept experiment. Imaging was performed on a 3 T Skyra MRI scanner equipped with a 20-channel head-neck coil (Siemens Healthineers, Erlangen, Germany). A polymethyl methacrylate (PMMA) phantom filled with agar gel (20 g/L) containing 1 g/L NaCl and 1.6 g/L $\mathrm{CuSO_{4}}$ was fabricated, as shown in Fig.~\ref{tphantom}. To minimize cooling and enhance fiber--gel contact, the agar gel was covered with a thin layer of oil. Four oil-filled reference samples beside the phantom tracked background phase drift during PRF thermometry. Thermal modulation was achieved by microwave heating (Supplementary Note S3). After heating, a preheated titanium rod (8 cm in length, 1 cm in diameter) was completely embedded in the soft solid agar phantom. The rod was parallel to $B_0$. The imaging mid-plane was horizontal and approximately tangent to, but slightly above, the bottom circumference of the rod.
Four fluorescence-lifetime fiber-optic temperature probes (IF-C2A4F20-H, Fuzhou Innovation Electronic Scie $\&$ Tech, Fuzhou, Fujian, China) were inserted directly into the soft solid phantom: probes I and IV lateral to the rod, about 2 cm from its surface, and probes II and III beyond the two rod ends (Fig.~\ref{tphantom}). The four-channel system had a specified accuracy of $\pm0.3\,^\circ\mathrm{C}$ and a readout increment of $0.1\,^\circ\mathrm{C}$. Because the fibers left insufficient signal at their tips, regions of interest (ROIs) I--IV were placed beside the probe insertion holes, with centres \nRoiDistAllMin{}--\nRoiDistAllMax{} mm from the rod, assuming little temperature difference between probe tip and ROI (sensitivity in Supplementary Note S4). ROI III was placed off the rod axis, at the rod corner, because the gel in front of that rod end had cracked along the axis (Fig.~\ref{tphantom}; also visible on MRI). ROI II lay within the susceptibility artifact zone and ROI III at its edge, so at similar distances they sampled different parts of the zone. ROIs I and IV were outside the artifact zone. Each scan's temperature reference was the mean of the 1 Hz probe log over its data-acquisition window (Supplementary Note S1), corrected for a measured 51 s thermometer--scanner clock offset. Readings varied by at most $\nWinRangeMax{}\,^\circ\mathrm{C}$ within any window, which bounds the probe error from cooling during acquisition.

\subsection{2DVSMSI}

The 2DMSI sequence uses a single-shot TSE readout and reduces metallic artifacts via selective excitation of finite spectral/spatial regions, thereby minimizing dephasing \cite{weber_mr_2017}. By inverting the slice selection gradient, the sequence selects a frequency bin, which limits the off-resonance range, and hence the distortion, within each bin image. Repeating the acquisition with different RF modulations covers adjacent frequency bins, and the individual bin images are combined to form the final composite image.

\begin{figure*}[!t]
\centering
\includegraphics[width=0.55\textwidth]{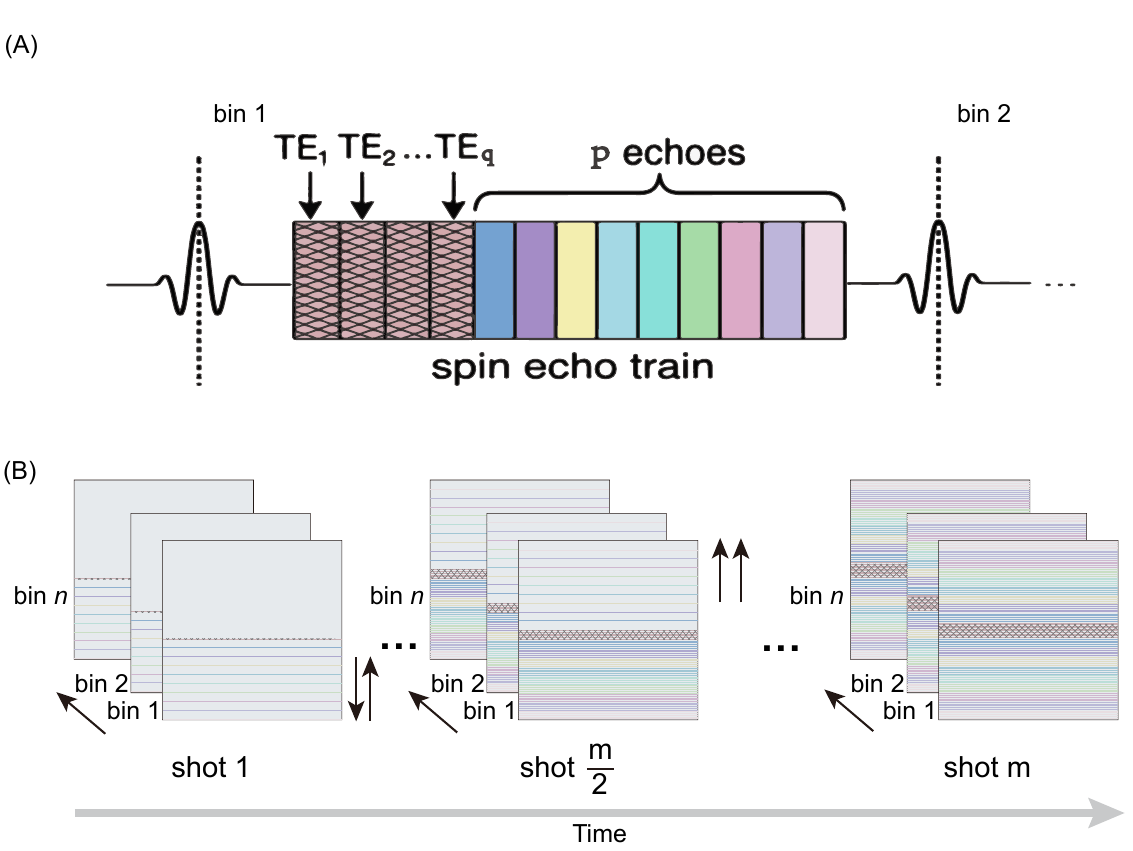}
\caption{Schematic of the 2DVSMSI-Full acquisition. (A) Single-bin acquisition. Within one spin echo train, the first $q$ echoes (shaded; $q=4$; vertical arrows) repeatedly sample the same central k-space line to produce images at different TEs, while the remaining $p$ echoes ($p=9$) cover peripheral k-space and are shared among these images. (B) Multi-shot, multi-bin sequential acquisition. Each box is one frequency bin; echoes with the same index belong to regions of the same color. Within each shot, one echo train is acquired for every bin (oblique arrows, bin 1 to bin $n$; order in the text) before the next shot begins; double arrows show the sequential k-space order within a shot (left) and across shots (right). The gray arrow indicates time. $m$, number of shots ($m=10$); $n$, number of bins ($n=12$).}
\label{t5}
\end{figure*}

2DVSMSI is a multi-shot extension of 2DMSI that incorporates view sharing. View sharing \cite{bernstein_handbook_2004} is a reconstruction strategy in which some k-space data are reused across multiple MRI raw data sets to generate several different images, thereby reducing the time required to acquire a complete set of k-space views. Fig.~\ref{t5} illustrates the acquisition scheme of 2DVSMSI-Full. In each shot, the sequence cycles through all 12 frequency bins in an interleaved odd-then-even order, and within each bin a full 13-echo train is acquired. Because the central k-space region primarily determines image contrast and signal intensity, the first $q=4$ echoes in each echo train repeatedly acquire the same central phase-encoding line, generating images at four acquired echo times (TEs; 8, 16, 24 and 32 ms) (Fig.~\ref{t5}(A)). The first echo was not used for fitting: unlike later echoes, it has no stimulated or indirect echo contributions from imperfect refocusing and therefore departs from their decay; skipping it reduces, but does not remove, the resulting bias \cite{mcphee2018limitations}. The subsequent $p=9$ echoes sample peripheral lines progressively farther from the k-space center, and these peripheral data are shared among the four echo images. Across the 10 imaging shots, the repeated central lines form a 10-line central region, and 100 phase-encoding lines are acquired in total (Fig.~\ref{t5}(B)). The 2DVSMSI-PFA variant is identical to the fully sampled version except that a partial-Fourier fraction of 0.6 is applied in the phase-encoding dimension. Its phase-encoding order is rearranged but remains centric; the numbers of central ($q$) and peripheral ($p$) echoes are unchanged, while 6 imaging shots acquire a 6-line central region and 60 lines in total. Each variant used one additional dummy shot.

\subsection{Apparent-$T_2$-Based Thermometry}

$T_2$-based thermometry needs no inversion-recovery (IR) preparation, which in $T_1$-based 2DMSI thermometry requires images at several inversion times \cite{weber_mr_2017}. We implemented $T_2$-sensitive thermometry with the 2DVSMSI sequence.

\subsubsection{Theoretical Framework of Apparent-$T_2$ Thermometry}

Because peripheral k-space data were shared among images with different TEs, the fitted parameter was considered a sequence-specific apparent $T_2$, denoted $T_{2,\mathrm{app}}$, rather than conventional multi-echo spin-echo $T_2$. Signal magnitudes were fitted voxel-wise to a two-parameter model:
\begin{equation}
 J(a,T_{2,\mathrm{app}})=\sum_{n=1}^{N_e}\left(S_n-ae^{-TE_n/T_{2,\mathrm{app}}}\right)^2.
 \label{e2}
\end{equation}
Here $a$ is a fitted amplitude, $S_n$ is the magnitude signal at $TE_n$, $J$ is the sum of squared residuals and $N_e=3$ denotes the fitted echoes at 16, 24 and 32 ms ($TE_1$--$TE_3$). The parameters $a$ and $T_{2,\mathrm{app}}$ were estimated by minimizing $J$. We adopted reduced-dimension nonlinear least squares \cite{barral_robust_2010}: $T_{2,\mathrm{app}}$ was obtained by a one-dimensional search and $a$ was determined in closed form.
\begin{equation}
 \begin{cases}
 \hat a(T_{2,\mathrm{app}})=\dfrac{\sum_{n=1}^{N_e}S_ne^{-TE_n/T_{2,\mathrm{app}}}}{\sum_{n=1}^{N_e}e^{-2TE_n/T_{2,\mathrm{app}}}},\\[2.5ex]
 \hat T_{2,\mathrm{app}}=\underset{T_{2,\mathrm{app}}}{\operatorname{arg\,min}}\;J\bigl(\hat a(T_{2,\mathrm{app}}),T_{2,\mathrm{app}}\bigr).
 \end{cases}
 \label{e3}
\end{equation}
This converts the multiparameter minimization into a one-dimensional search without an initial estimate. The search range extended up to 400 ms with a step of 0.05 ms; zero-valued estimates (signal below the display threshold; Supplementary Note S2) were excluded from temperature mapping.

\subsubsection{Acquisition Protocol}
\label{sec:acq}

To cover the artifact region near the metal implant, 12 frequency bins were acquired with a repetition time (TR) of 5000 ms, four echoes at 8, 16, 24 and 32 ms, a $265.8\times256$ mm$^2$ field of view (readout $\times$ phase encoding), a 5 mm slice thickness, a $100\times100$ matrix, a TSE factor of 13 and a readout bandwidth of 1.9 kHz/pixel. The native in-plane resolution was $2.66\times2.56$ mm$^2$ (Supplementary Note S3). A $100\times100$ matrix was used instead of $128\times128$ to increase the signal-to-noise ratio (SNR) with larger voxels and to shorten the acquisition with fewer phase-encoding steps and shots. Acquisition lasted 35 s with PFA (6 imaging shots plus a dummy shot) or 55 s with full sampling (10 imaging shots plus a dummy shot). The nominal excitation bandwidth was 1.25 kHz (Hanning-apodized sinc pulse, time--bandwidth product 1.5, duration 1.2 ms). Excitation and refocusing pulses had flip angles of $90^\circ$ and $180^\circ$ (constant across the echo train), with equal slice widths. Bin centers were spaced by 0.9 kHz from $-5.4$ to $+4.5$ kHz, adopting the 12-bin, 0.9 kHz design and composite-image strategy of \cite{weber_mr_2017}, whose range was $-4.5$ to $+5.4$ kHz. All bins were acquired within one TR in the order $(5,3,1,11,9,7,4,2,0,10,6,8)$ to reduce saturation between adjacent bins and between excitation and refocusing slices. 2DVSMSI was programmed in Pulseq \cite{layton_pulseq_2017}; GRE used the vendor's sequence (Section~\ref{sec:prf}).
During a cooling period of approximately \nCoolMin{} min, \nNumTpWord{} sets of maps (time points 1--\nNumTp{}, numbered in acquisition order) were acquired for each variant, at mean temperature steps of approximately $\nTempStep{}\,^\circ\mathrm{C}$, over $\nTempMin{}$--$\nTempMax{}\,^\circ\mathrm{C}$. At each time point, GRE was acquired first, followed by 2DVSMSI-PFA, a repeated PFA scan used to estimate precision (Supplementary Note S4) and 2DVSMSI-Full.
Not every analysis used all \nNumTpWord{} time points. Calibration and LOOCV used all of them, with deviations referenced to each voxel's mean over all \nNumTpWord{} time points; any constant reference is absorbed by the ROI-specific intercepts, so slopes and LOOCV do not depend on it. The cross-modality comparison (temperature-change maps and Bland--Altman analysis) used time points \nBaFirstTp{}--\nBaLastTp{}, with references averaged over these. Time point 1 was excluded because its GRE scan was acquired about \nGapOneMin{} min (\nGapOneSec{} s) before its 2DVSMSI-PFA scan, versus \nGapOtherMinSec{}--\nGapOtherMaxSec{} s at the other time points. Time point 2 was excluded because its GRE phase deviated from the cooling trend (residual standard deviation (SD) from the trend of the other time points: $\nGreResSdTpTwo{}$ versus $\nGreResSdOthersMin{}$--$\nGreResSdOthersMax{}\,^\circ\mathrm{C}$ for the others) despite identical protocol and shim. Illustrated maps (GRE, 2DVSMSI-PFA and 2DVSMSI-Full), SNR and display thresholds use time point \nTpCmp{}, the earliest and warmest time point of the cross-modality set, except the GRE magnitude image, which was stored for time point 2 only (Supplementary Note S2).

\subsubsection{Data Processing and Analysis}

Data analysis was performed in MATLAB (R2023a, MathWorks, USA). Spectral bins were combined voxel-wise using either MIP (the maximum signal across bins) or SOS (the square root of the sum of squared bin signals) \cite{koch_multispectral_2009,weber_mr_2017}. Apparent-$T_2$ fitting, ROI placement, calibration and SNR estimation were performed on the native $100\times100$ grid. Fitted maps were resampled from the native $2.66\times2.56$ mm$^2$ grid to the $2\times2$ mm$^2$ grid by physical position for display and comparison with GRE data; resampling did not increase native spatial resolution and was not used to create additional calibration observations.
Partial-Fourier data were reconstructed with the projection-onto-convex-sets algorithm \cite{haacke_fast_1991,mcgibney_quantitative_1993}, using a publicly available MATLAB implementation \cite{michael_mri_2025} with 30 fixed iterations and minor modifications (Supplementary Note S3).
2DVSMSI SNR was calculated at time point \nSnrTp{} on the native grid in the reference rectangle used for cross-method comparison, with the noise SD obtained by a pseudo-multiple-replica method adapted from Robson et al. \cite{robson_comprehensive_2008} (Supplementary Note S2). Voxels below an intensity threshold were shown in black (Supplementary Note S2).
A $3\times3$-voxel ROI was placed beside each probe insertion hole on each method's own image and native grid, mainly by probe location; minor adjustments also considered calibration RMSE and between-ROI slope consistency, without a predefined rule. The selected centres differed by one voxel (\nRoiOffsetPfaFull{} mm) between PFA and Full and by \nRoiGapGreMin{}--\nRoiGapGreMax{} mm between GRE and 2DVSMSI; GRE ROI II was kept in place; at the 2DVSMSI ROI II positions, GRE retained only \nGreAtTwoMagMin{}--\nGreAtTwoMagMax{} of the remote-ROI magnitude (Supplementary Note S4). With each ROI kept or moved by up to one voxel per axis, which includes the other variant's position, the median overall SOS LOOCV RMSE over all \nNbrNumComb{} combinations of the four ROI positions was \nNbrRmsMedPfaSos{} (PFA) and \nNbrRmsMedFullSos{}$\,^\circ$C (Full) versus \nRmsOverallPfaSos{} and \nRmsOverallFullSos{}$\,^\circ$C as placed, so the reported errors are slightly optimistic; the between-ROI slope variation of SOS remained below that of MIP in \nNbrSosLtMipPfa{}\% and \nNbrSosLtMipFull{}\% of these combinations (Supplementary Note S4). ROI sizes (Supplementary Note S2) were not physically matched between modalities, because the slice thicknesses differed and a larger GRE ROI ($4\times4$ voxels) has no unique center at the probe-adjacent voxel.

In probe-based calibration, ROI spatial means were calibrated against the adjacent probe temperatures. For SOS, a common apparent-$T_2$ temperature coefficient $m_{2,\mathrm{app}}$ was estimated by an analysis-of-covariance model with an individual intercept for each ROI:
\begin{equation}
 y_{kt}=a_k+m_{2,\mathrm{app}}(T^{\mathrm{probe}}_{kt}-\bar T^{\mathrm{probe}}_k)+e_{kt}.
 \label{eq:pool}
\end{equation}
Here $y_{kt}$ is the mean apparent-$T_2$ deviation in ROI $k$ at time point $t$, and $\bar T^{\mathrm{probe}}_k$ is that ROI's mean probe temperature. Per-ROI slopes (each with its own intercept), with $R^2$, and their coefficient of variation (CV; sample SD of the four slopes divided by the absolute value of their mean) are reported descriptively. A common coefficient was used for the SOS maps, the primary bin combination, but not for MIP, whose per-ROI slopes differed much more between ROIs; no test or threshold was applied.
Because the four ROIs were measured within one acquisition, the \nNumTpWord{} time points were resampled with replacement as intact clusters carrying all four ROIs, so the interval does not assume independent ROI residuals. The common slope was refitted on 20\,000 resampled datasets, and its 95\% confidence interval (CI) was defined by the 2.5th and 97.5th percentiles (Supplementary Note S1). The PFA-minus-Full difference of the common slopes was bootstrapped with the same resampled time points for both variants.
The calibration coefficients were fitted to all \nNumTpWord{} time points. LOOCV evaluated, for each ROI and variant, how well such a per-ROI calibration (own slope and intercept, so a probe is needed at every location) predicts an unused time point: each time point in turn was held out, the calibration was refitted to the other \nNumTrainWord{}, and the held-out time point was converted to a temperature estimate. Errors (estimate minus probe) were summarized as RMSE, mean absolute, mean signed (bias) and maximum absolute error over the \nNumTpWord{} held-out predictions. Overall LOOCV RMSE pooled the \nNumPredRoi{} held-out ROI predictions. As a secondary metric, a common-coefficient LOOCV refitted, in every fold, the model used for the temperature maps (one common slope plus ROI intercepts) for SOS and, to show why it is not used, for MIP. With a single phantom and one cooling series, results are reported with interval estimates rather than hypothesis tests: intervals for the overall LOOCV RMSE resample whole held-out time points (20\,000 draws; fixed seed, Supplementary Note S1), and intervals from only \nNumTpWord{} clusters are approximate and may be narrow.

Because probe-based calibration needs a probe at every location, we also tested a calibration without probes (PRF-based calibration): the common SOS coefficient was fitted in remote ROIs I and IV against time-interpolated PRF temperatures (literature coefficient, 0.01 ppm/$^\circ$C) over time points 1--\nFarCalLastTp{} and applied to near-rod ROIs II and III at time points \nFarTestFirstTp{}--\nNumTp{}, whose probes supplied only the starting temperature and the error reference; no probe temperatures entered this coefficient fit after the ROIs had been selected (Supplementary Note S4).
SOS temperature-change maps used the probe-calibrated common coefficient of each acquisition:
\begin{equation}
 \Delta T=\frac{T_{2,\mathrm{app}}-\overline{T}_{2,\mathrm{app}}}{m_{2,\mathrm{app}}},\qquad
 T_{\mathrm{display}}=T_{\mathrm{ref}}+\Delta T.
 \label{e4}
\end{equation}
Here $\overline{T}_{2,\mathrm{app}}$ is the mean at each voxel over time points \nBaFirstTp{}--\nBaLastTp{}, and $T_{\mathrm{ref}}$ is the mean of the probe temperatures across ROIs over time points \nBaFirstTp{}--\nBaLastTp{} for the corresponding variant (Section~\ref{sec:acq}). Invalid estimates were excluded.
For exploratory Bland--Altman comparison, 2DVSMSI temperature-change maps were resampled onto the native $128\times128$ GRE grid by physical position, and a reference rectangle (rows 51--90, columns 45--50; \nNumBoxVox{} voxels) was compared over time points \nBaFirstTp{}--\nBaLastTp{} (\nNumPairs{} pairs; exclusions in Section~\ref{sec:acq}). The 95\% limits of agreement (LOA; $\pm1.96$ SD) are descriptive because pooled pairs repeat the same voxels. Proportional agreement was the Deming slope of 2DVSMSI on GRE temperature change, with error-variance ratios from triple collocation \cite{grubbs_estimating_1948,mccoll_extended_2014} (Supplementary Note S3).

\subsection{PRF Thermometry}
\label{sec:prf}

PRF thermometry was performed using an RF-spoiled dual-echo GRE sequence with TR = 100 ms, TE = 5.00 and 7.46 ms, flip angle = $36^\circ$, field of view = $256\times256$ mm$^2$, slice thickness = 3 mm, matrix = $128\times128$ (2.0 mm in-plane), readout bandwidth = 500 Hz/pixel and scan time = \nGreScanSec{} s (data-acquisition window \nGreWinSec{} s). The PRF phase was taken from the scanner's phase-difference image between the two echoes, so the effective echo-time difference was $\Delta TE=2.46$ ms. The phase images were converted to radians with the fixed rescale in the Digital Imaging and Communications in Medicine (DICOM) header, identical for all frames. The short $\Delta TE$ limits phase wrapping at the cost of lower phase sensitivity, and the short echo times limit dephasing-related signal loss near metal. The imaging mid-planes of 2DVSMSI-PFA, 2DVSMSI-Full and GRE coincided. PRF was treated as a comparison method rather than a reference standard, particularly in peri-implant regions where susceptibility-related signal loss and phase instability were expected.
Phase was unwrapped along the temporal dimension on a voxel-by-voxel basis, without spatial unwrapping. For calibration, the phase reference was the voxel-wise mean over all \nNumTpWord{} time points; for the temperature-change maps it was the mean over time points \nBaFirstTp{}--\nBaLastTp{}. The electron-screening change $\Delta s$ was calculated from the phase deviation $\Delta\Phi$ as
\begin{equation}
 \Delta s=-\frac{\Delta\Phi}{\Delta TE\,\gamma B_0},
 \label{e5}
\end{equation}
adapted from \cite{weber_mr_2017}, where $\gamma=2\pi\bar\gamma$ is the gyromagnetic ratio ($\bar\gamma=\nGammaBar{}$ MHz/T), $B_0$ the static magnetic field ($\nBZero{}$ T, the DICOM-header imaging frequency of $\nFZeroMHz{}$ MHz divided by $\bar\gamma$; nominal 3 T) and $\Delta TE$ the echo-time difference. The four oil-reference regions were combined into a single mask, and their mean phase drift was subtracted at each time point. This correction was a spatially uniform zeroth-order offset; no spatial polynomial was fitted. The PRF shift of water arises from hydrogen bonding \cite{hindman_proton_1966}, and oil, which has no hydrogen bonds, is not expected to show a temperature-dependent PRF shift \cite{weber_mr_2017}; the oil references therefore track background phase drift only. The probe temperature of each GRE scan was used for calibration and LOOCV on the native GRE grid. For the exploratory temperature-change map comparison, the empirical coefficient was the mean of the two remote-ROI coefficients (ROIs I and IV), rather than a coefficient estimated in the artifact zone.

\section{Results}
\label{expr}

\subsection{Qualitative Comparison of Image Reconstruction and Sequence Performance}

\begin{figure}[!t]
\centering
\subfloat[]{\includegraphics[width=0.31\linewidth]{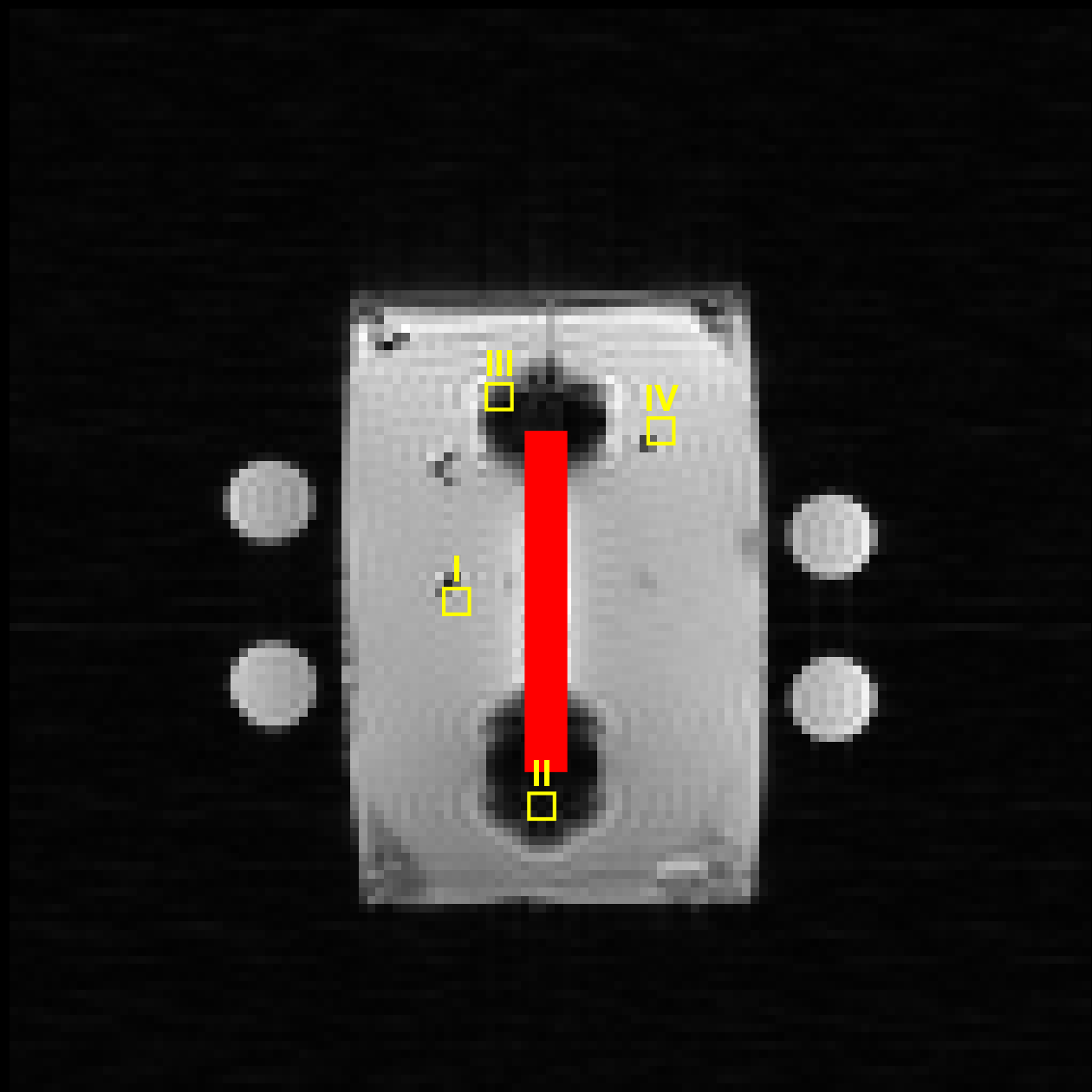}\label{fig:C}}\hfil
\subfloat[]{\includegraphics[width=0.31\linewidth]{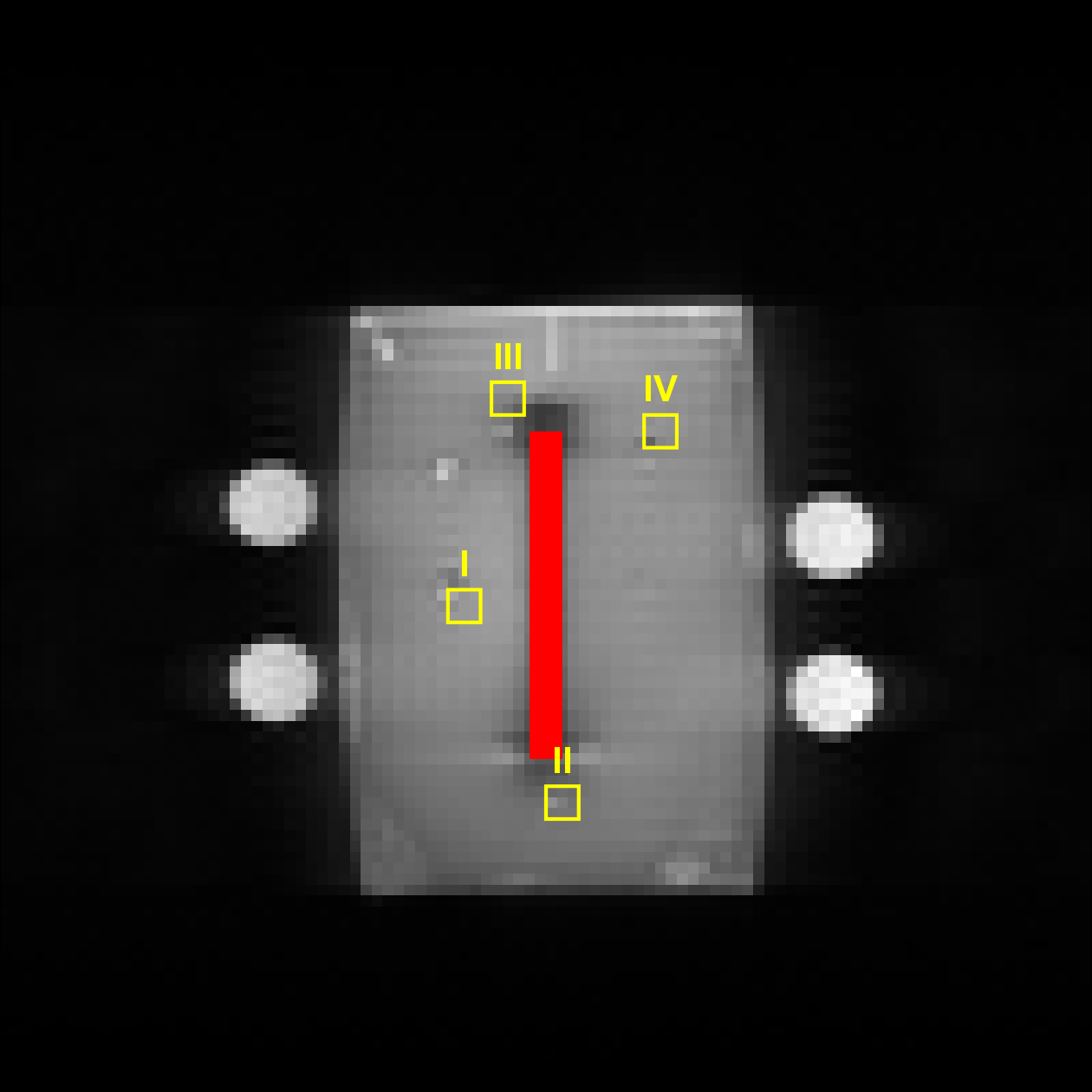}\label{fig:D}}\hfil
\subfloat[]{\includegraphics[width=0.31\linewidth]{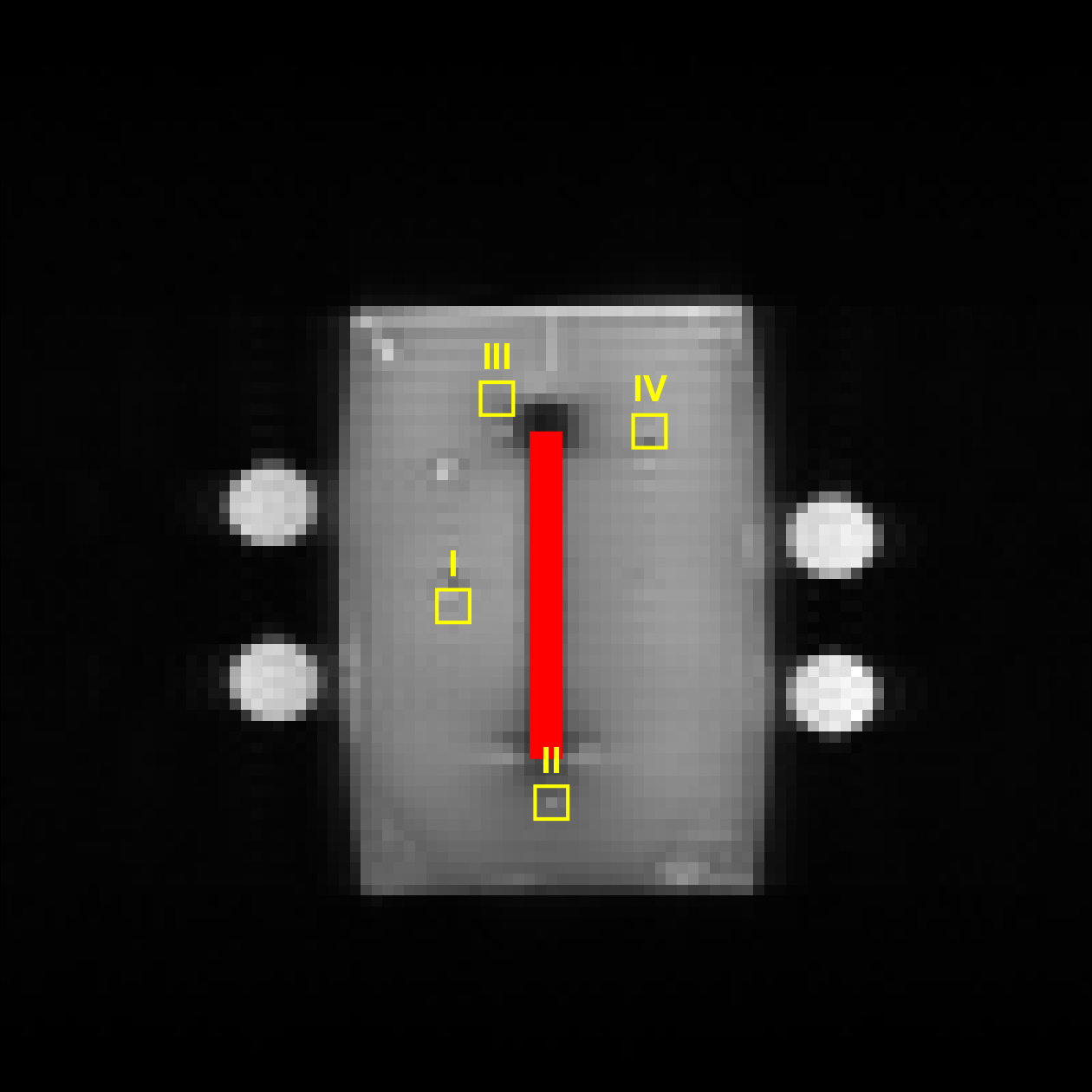}\label{fig:E}}
\caption{MR images obtained with different sequences. (A) GRE; (B) 2DVSMSI-PFA-SOS; (C) 2DVSMSI-Full-SOS. The GRE panel shows the first-echo (TE 5.00 ms) magnitude image of time point 2, the only stored GRE magnitude image; the 2DVSMSI panels show time point \nTpCmp{} at the first fitted effective TE (16 ms). All panels show probe-adjacent ROIs I--IV. Solid red bars mark the titanium rod. Each panel has its own automatic intensity window; the artifact comparison is qualitative.}
\label{t2}
\end{figure}

\begin{table*}[!t]
\centering
\caption{Native-Grid Calibration Coefficients and Within-Series LOOCV RMSEs}
\label{b1}
\footnotesize
\setlength{\tabcolsep}{4pt}
\begin{tabular}{llrrrrrr}
\toprule
Sequence & Quantity & ROI I & ROI II & ROI III & ROI IV & CV (\%) & Time (s)\\
\midrule
 & Distance, GRE/PFA/Full (mm) & \nRoiDistGreI{}/\nRoiDistPfaI{}/\nRoiDistFullI{} & \nRoiDistGreII{}/\nRoiDistPfaII{}/\nRoiDistFullII{} & \nRoiDistGreIII{}/\nRoiDistPfaIII{}/\nRoiDistFullIII{} & \nRoiDistGreIV{}/\nRoiDistPfaIV{}/\nRoiDistFullIV{} & & \\
GRE & $\alpha$ ($10^{-8}/^\circ$C) & \nAlphaGreI{} & \nAlphaGreII{} & \nAlphaGreIII{} & \nAlphaGreIV{} & & \nGreScanSec{}\\
 & LOOCV RMSE ($^\circ$C) & \nRmseGreI{} & \nRmseGreII{} & \nRmseGreIII{} & \nRmseGreIV{} & & \\
2DVSMSI-PFA-SOS & $m_{2,\mathrm{app}}$ (ms/$^\circ$C) & \nSlopePfaSosI{} & \nSlopePfaSosII{} & \nSlopePfaSosIII{} & \nSlopePfaSosIV{} & \nCvPfaSos{} & 35\\
 & LOOCV RMSE ($^\circ$C) & \nRmsePfaSosI{} & \nRmsePfaSosII{} & \nRmsePfaSosIII{} & \nRmsePfaSosIV{} & & \\
2DVSMSI-Full-SOS & $m_{2,\mathrm{app}}$ (ms/$^\circ$C) & \nSlopeFullSosI{} & \nSlopeFullSosII{} & \nSlopeFullSosIII{} & \nSlopeFullSosIV{} & \nCvFullSos{} & 55\\
 & LOOCV RMSE ($^\circ$C) & \nRmseFullSosI{} & \nRmseFullSosII{} & \nRmseFullSosIII{} & \nRmseFullSosIV{} & & \\
2DVSMSI-PFA-MIP & $m_{2,\mathrm{app}}$ (ms/$^\circ$C) & \nSlopePfaMipI{} & \nSlopePfaMipII{} & \nSlopePfaMipIII{} & \nSlopePfaMipIV{} & \nCvPfaMip{} & 35\\
 & LOOCV RMSE ($^\circ$C) & \nRmsePfaMipI{} & \nRmsePfaMipII{} & \nRmsePfaMipIII{} & \nRmsePfaMipIV{} & & \\
2DVSMSI-Full-MIP & $m_{2,\mathrm{app}}$ (ms/$^\circ$C) & \nSlopeFullMipI{} & \nSlopeFullMipII{} & \nSlopeFullMipIII{} & \nSlopeFullMipIV{} & \nCvFullMip{} & 55\\
 & LOOCV RMSE ($^\circ$C) & \nRmseFullMipI{} & \nRmseFullMipII{} & \nRmseFullMipIII{} & \nRmseFullMipIV{} & & \\
\bottomrule
\end{tabular}
\par\smallskip
\parbox{0.9\textwidth}{\footnotesize Distance: ROI centre to rod outline on each method's own image. CV, between-ROI coefficient of variation of the four slopes. Overall LOOCV RMSE ($^\circ$C) with 95\% cluster-bootstrap interval (\nNumTpWord{} resampled time points; approximate): PFA-SOS \nRmsOverallPfaSos{} [\nRmsBootLoPfaSos{}, \nRmsBootHiPfaSos{}]; Full-SOS \nRmsOverallFullSos{} [\nRmsBootLoFullSos{}, \nRmsBootHiFullSos{}]; GRE remote ROIs I and IV \nRmsBootGreRemote{} [\nRmsBootLoGreRemote{}, \nRmsBootHiGreRemote{}]; GRE near ROIs II and III \nRmsBootGreNear{} [\nRmsBootLoGreNear{}, \nRmsBootHiGreNear{}]. SOS and MIP overall values are calculated across the \nNumPredRoi{} held-out ROI predictions (Supplementary Table S1).}
\end{table*}

\begin{figure*}[!t]
\centering
\includegraphics[width=0.57\textwidth]{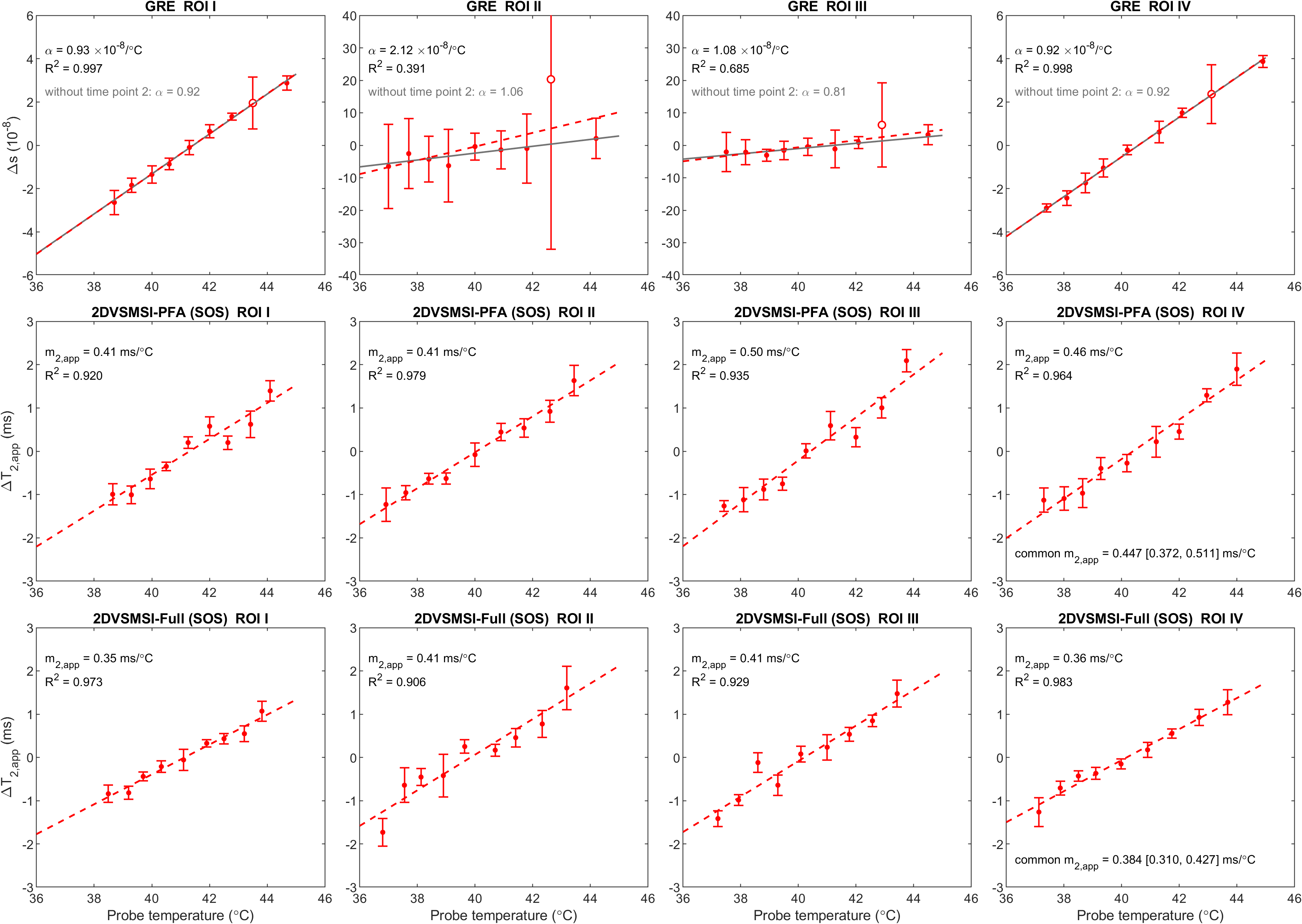}
\caption{Temperature calibration across ROIs I--IV: GRE, 2DVSMSI-PFA-SOS and 2DVSMSI-Full-SOS (top to bottom). Points show \nNumTpWord{} ROI means with linear fits; annotations give per-ROI slope and $R^2$, and the rightmost SOS panels the common coefficient with its cluster-bootstrap 95\% CI. Error bars: $\pm1$ SD across the nine voxels of each ROI, not the cluster-bootstrap CI of the common slope. Open GRE markers show time point 2, whose phase deviated from the cooling trend (Section~\ref{sec:acq}; ROI II error bar clipped); gray lines and $\alpha$ values exclude it. MIP: Supplementary Fig. S1.}
\label{t3}
\end{figure*}

Supplementary Fig. S5 compares MIP and SOS reconstructions of 2DVSMSI-PFA data. MIP generated circular artifacts at the ends of the rod. SOS reduced these artifacts and gave more consistent calibration slopes across the four probe-adjacent ROIs (Section~III-B), so SOS was used for the primary temperature analysis. In the GRE image (Fig.~\ref{t2}(A)), black dots indicate the fiber-optic probe positions. Near-rod artifacts appeared less prominent in both 2DVSMSI variants than in GRE, although PFA (Fig.~\ref{t2}(B)) appeared slightly blurrier than Full (Fig.~\ref{t2}(C)).
Fitting the MIP and SOS apparent-$T_2$ maps for one acquisition required a median of \nFitMedian{} s (range, \nFitMin{}--\nFitMax{} s) on a laptop computer (Intel Core i7-10750H, 6 cores, 2.60 GHz; 32 GB memory), excluding reconstruction.
At time point \nSnrTp{}, SNR was \nSnrPfaSos{} (SOS) and \nSnrPfaMip{} (MIP) for 2DVSMSI-PFA and \nSnrFullSos{} (SOS) and \nSnrFullMip{} (MIP) for 2DVSMSI-Full.

\subsection{Temperature Sensitivity Calibration}

Table~\ref{b1} lists the probe-based calibration results (further error metrics: Supplementary Table S1). With SOS, within-series LOOCV RMSE ranged from $\nRmseMinSos{}$ to $\nRmseMaxSos{}\,^\circ\mathrm{C}$ across the four ROIs and both acquisitions, and the overall RMSE was $\nRmsOverallPfaSos{}\,^\circ\mathrm{C}$ for PFA-SOS and $\nRmsOverallFullSos{}\,^\circ\mathrm{C}$ for Full-SOS. PFA-SOS RMSEs in peri-implant ROIs II and III were $\nRmsePfaSosII{}$ and $\nRmsePfaSosIII{}\,^\circ\mathrm{C}$, respectively, compared with $\nRmseFullSosII{}$ and $\nRmseFullSosIII{}\,^\circ\mathrm{C}$ for Full-SOS. With a single cooling series, these differences are descriptive.

In Fig.~\ref{t3}, positive coefficients indicated increasing apparent $T_2$ with temperature in the agar phantom over the sampled temperatures.
The between-ROI slope CVs for SOS were \nCvPfaSos{}\% (PFA) and \nCvFullSos{}\% (Full), and the common SOS coefficients were $\nPoolPfaSos{}$ (95\% CI $[\nPoolLoPfaSos{},\nPoolHiPfaSos{}]$) and $\nPoolFullSos{}$ ($[\nPoolLoFullSos{},\nPoolHiFullSos{}]$) ms/$^\circ\mathrm{C}$. Relative calibration-slope CI half-widths were \nRelHwPfaSos{}\% and \nRelHwFullSos{}\%, i.e. about $\nUncEightPfaSos{}$/$\nUncEightFullSos{}\,^\circ\mathrm{C}$ at $\Delta T=8\,^\circ\mathrm{C}$ (the experiment spanned $\nTempSpan{}\,^\circ\mathrm{C}$). The PFA-minus-Full difference of the common coefficients was $\nPairDiff{}$ ms/$^\circ\mathrm{C}$ (paired cluster-bootstrap 95\% CI $[\nPairDiffLo{},\nPairDiffHi{}]$); the interval includes zero, so the phantom data do not establish a difference between the acquisitions. A common MIP coefficient was not used for the temperature maps, because its per-ROI slopes differed much more between ROIs (CVs \nCvPfaMip{}\% for PFA and \nCvFullMip{}\% for Full). The overall MIP LOOCV RMSE was $\nRmsOverallPfaMip{}$ (PFA) and $\nRmsOverallFullMip{}\,^\circ\mathrm{C}$ (Full), the latter lower than Full-SOS ($\nRmsOverallFullSos{}\,^\circ\mathrm{C}$), but the strongly varying MIP slopes did not support a common spatial calibration: with the common coefficient used for the maps, the overall LOOCV RMSE was $\nRmsOverallCommonPfaSos{}$ and $\nRmsOverallCommonFullSos{}\,^\circ\mathrm{C}$ for PFA-SOS and Full-SOS but $\nRmsOverallCommonPfaMip{}$ and $\nRmsOverallCommonFullMip{}\,^\circ\mathrm{C}$ for PFA-MIP and Full-MIP (Supplementary Table S1).
For GRE, remote ROIs I and IV had empirical PRF coefficients of $\nAlphaGreI{}$ and $\nAlphaGreIV{}\times10^{-8}/^\circ\mathrm{C}$ and LOOCV RMSEs of $\nRmseGreI{}$ and $\nRmseGreIV{}\,^\circ\mathrm{C}$. The remote coefficient, approximately $\nAlphaGreRemoteTwo{}\times10^{-8}/^\circ\mathrm{C}$, is close to the commonly reported water PRF coefficient of 0.01 ppm/$^\circ\mathrm{C}$ \cite{blackwell_proton_2022}. RMSE increased to $\nRmseGreII{}\,^\circ\mathrm{C}$ in ROI II and $\nRmseGreIII{}\,^\circ\mathrm{C}$ in ROI III; without time point 2, $\nGreSensRmseII{}$ and $\nGreSensRmseIII{}\,^\circ\mathrm{C}$, still above remote values and the near-rod 2DVSMSI LOOCV RMSE on the same time points (\nRmsNearNoTwoPfaSos{} for PFA-SOS, \nRmsNearNoTwoFullSos{}$\,^\circ\mathrm{C}$ for Full-SOS; Supplementary Note S3).

With PRF-based calibration (coefficient fitted against PRF in remote ROIs I and IV), near-rod RMSE at time points \nFarTestFirstTp{}--\nNumTp{} was \nFarRmsePfaFwdII{}/\nFarRmsePfaFwdIII{} (ROIs II/III) for PFA-SOS and \nFarRmseFullFwdII{}/\nFarRmseFullFwdIII{}$\,^\circ\mathrm{C}$ for Full-SOS; three alternative calibration schedules gave \nFarSensMinPfa{}--\nFarSensMaxPfa{} and \nFarSensMinFull{}--\nFarSensMaxFull{}$\,^\circ\mathrm{C}$, respectively (Supplementary Table S3). PRF temperatures in ROIs II/III, computed with the literature coefficient and no probe calibration, gave \nFarGreRmseII{}/\nFarGreRmseIII{}$\,^\circ\mathrm{C}$ at the same time points.

Supplementary Fig. S4 shows the time-point-\nTpCmp{} $\Delta s$ and apparent-$T_2$ deviation maps without the oil references. GRE data were disrupted near the rod, whereas both SOS reconstructions retained coverage closer to the implant; accuracy was evaluated only in probe-adjacent ROIs.

\subsection{Temperature Mapping and Quantitative Agreement With PRF Thermometry}

\begin{figure}[!t]
\centering
\includegraphics[width=\linewidth]{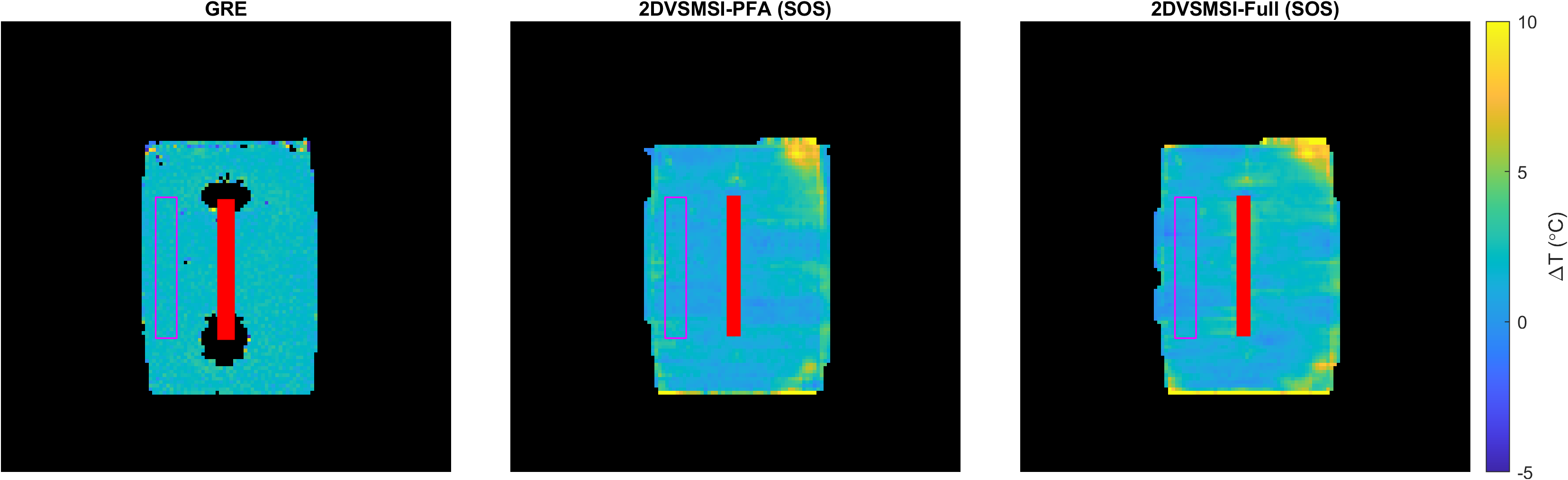}
\caption{Temperature-change maps at time point \nTpCmp{}, from left to right: GRE, 2DVSMSI-PFA-SOS and 2DVSMSI-Full-SOS. Probe temperatures are given in Supplementary Fig. S2. The common scale is $-5$ to $+10\,^\circ\mathrm{C}$; invalid and background pixels are shown in black. Magenta open rectangles mark the Bland--Altman reference region (\nNumBoxVox{} voxels per time point on the $128\times128$ grid). The 2DVSMSI maps are resampled to the GRE grid by physical position; oil bottles and background are excluded. Solid red bars mark the titanium rod.}
\label{t4}
\end{figure}

Fig.~\ref{t4} presents the three temperature-change maps relative to each modality's mean over time points \nBaFirstTp{}--\nBaLastTp{}. Absolute maps, for visualization only because a uniform baseline could not be verified, are in Supplementary Fig. S2.
In the reference rectangle, the 95\% LOA (2DVSMSI minus GRE) were $\pm\nBaLoaPfa{}\,^\circ\mathrm{C}$ for PFA-SOS and $\pm\nBaLoaFull{}\,^\circ\mathrm{C}$ for Full-SOS (Supplementary Fig. S3); the pooled bias is zero by construction, and per-time-point biases ranged from $\nBaBiasMin{}$ to $\nBaBiasMax{}\,^\circ\mathrm{C}$ (Supplementary Table S2). Deming slopes were $\nDemPfa{}$ ($[\nDemLoPfa{},\nDemHiPfa{}]$) for PFA-SOS and $\nDemFull{}$ ($[\nDemLoFull{},\nDemHiFull{}]$) for Full-SOS; the Full-SOS CI excluded 1 if GRE error was negligible, so Full-SOS may underestimate temperature change relative to GRE (Supplementary Note S3). These results describe agreement in the reference region rather than accuracy inside the metal-induced signal-loss zone.

\section{Discussion}
\label{discussion}

In this phantom proof-of-concept study, the proposed method enabled $T_2$-sensitive multispectral temperature estimation near a titanium rod from single-slice acquisitions of 35--55 s. Under the tested protocol, PRF agreed closely with the remote probes in this series but deteriorated near the rod.

SOS calibration slopes varied much less across the four probe-adjacent ROIs than MIP slopes, which supported SOS as the primary combination in this dataset, although Full-MIP had a lower aggregate LOOCV RMSE than Full-SOS.

The 95\% CI of the paired bootstrap difference between the PFA and Full common coefficients included zero, so this phantom did not demonstrate an acquisition-specific coefficient. Because partial-Fourier reconstruction, echo-pathway contributions and view sharing can affect the fitted parameter, each variant was calibrated separately as a precaution.

Unlike IR-prepared $T_1$ mapping \cite{weber_mr_2017} and the rapid 2DMSI method, whose minimum detectable temperature change was approximately $2.5\,^\circ\mathrm{C}$ at an SNR of 100 (muscle, below $43\,^\circ\mathrm{C}$) \cite{weber_mri_2018}, the present approach fits a sequence-specific apparent $T_2$ from multiple TEs without IR preparation and uses view sharing, providing estimates from 35--55 s acquisitions. Weber et al. reported a thermometry uncertainty, defined as the SD of probe minus calibration-fit temperatures, of $0.8$--$1.4\,^\circ\mathrm{C}$ with about 5 min per $T_1$ map (and $\leq0.4\,^\circ\mathrm{C}$ for remote PRF thermometry) \cite{weber_mr_2017}; computed the same way, 2DVSMSI-SOS gave $\nSdFitSosMin{}$--$\nSdFitSosMax{}\,^\circ\mathrm{C}$ from 35--55 s acquisitions. This is not a head-to-head comparison, because the phantoms, temperature ranges and scanners differ. A same-session IR-2DMSI $T_1$ comparison was not performed by design: the phantom cooled by about $\nCoolRate{}\,^\circ\mathrm{C}$/min, so a 5 min $T_1$ map would span about $\nCoolFiveMin{}\,^\circ\mathrm{C}$, comparable to the errors being compared. Denser echo sampling, which adds $180^\circ$ refocusing pulses per second, reached the scanner's specific absorption rate (SAR) limit during protocol setup; SAR is a known constraint of spin-echo-based imaging near metal \cite{hargreaves_metal_2011,koch_imaging_2011}. Rapid 2DMSI acquired each bin's 70 phase encodes in one echo train within 0.5 s, i.e., at least 140 refocusing pulses per second, versus about 31 here (12 bins $\times$ 13 echoes per 5 s TR), but its refocusing flip angle and SAR were not reported \cite{weber_mri_2018}. Lower refocusing flip angles reduce TSE RF power \cite{hennig_traps_2003} but would change the apparent $T_2$ and require recalibration.
In patients, where probes are unavailable, PRF-based calibration away from the implant, where PRF is reliable and largely tissue independent in aqueous tissues \cite{blackwell_proton_2022}, could replace probe-based calibration; here its primary schedule gave near-rod RMSE of \nFarRmsePfaFwdIII{}--\nFarRmseFullFwdII{}$\,^\circ\mathrm{C}$ but yields only temperature changes unless the starting temperature is known, assumes a spatially uniform coefficient and was tested in one session only.

We evaluated feasibility during one cooling series in a single agar phantom with one titanium rod parallel to $B_0$. Between-run reproducibility, other rod orientations or implant metals, and ex vivo or in vivo tissue were not tested; back-to-back repeated PFA acquisitions gave a test--retest SD of \nPrecSd{}$\,^\circ\mathrm{C}$ for a single temperature estimate (Supplementary Note S4) but do not replace an independent repetition. With only four ROIs, the between-ROI slope CV cannot separate fitting noise from true spatial variation of the coefficient. The calibration spanned only $\nTempMin{}$--$\nTempMax{}\,^\circ\mathrm{C}$; a wider range (e.g., 20--50\,$^\circ$C, after verifying linearity) with more time points should narrow the coefficient CI. Over a 30\,$^\circ$C calibration, Weber et al. reported $21.8\pm1.3$ ms/$^\circ$C (about 6\%) across four ROIs \cite{weber_mr_2017}, versus CVs of \nCvPfaSos{}\% and \nCvFullSos{}\% here. The reported errors characterize the probe-adjacent ROIs (\nRoiDistAllMin{}--\nRoiDistAllMax{} mm from the rod surface) within the same cooling series, and the temperature dependence in agar cannot be transferred directly to muscle, fat or thermally damaged tissue. With 35--55 s acquisitions plus fitting (end-to-end latency not measured), the method may suit slowly varying heating but not second-scale monitoring of RF-induced implant heating; the sequence's own heating near implants was not evaluated.

\section{Conclusion}

The proposed 2DVSMSI method enabled $T_2$-sensitive multispectral MR temperature estimation from sub-minute single-slice acquisitions near a titanium rod in an agar phantom. SOS calibration slopes varied less across the four probe-adjacent ROIs than MIP slopes, and partial-Fourier acquisition shortened the scan from 55 to 35 s. In the imaged slice, both SOS reconstructions retained signal closer to the implant than GRE, and in probe-adjacent regions their near-rod errors were smaller than those of PRF with probe-based calibration; with PRF-based calibration this held more often where GRE magnitude was under a quarter of the remote level than where it was at least half (Supplementary Note S4). It may complement PRF thermometry near titanium implants during slowly varying heating, such as hyperthermia, once validated in tissue.

\section*{Acknowledgment}

This work was supported by the National Natural Science Foundation of China (Nos. 82572374 and 62301010) and the Beijing Natural Science Foundation (No. L2609029). The authors declare no conflict of interest.

Generative artificial intelligence tools (Anthropic Claude Code and OpenAI ChatGPT/Codex) assisted in writing and refactoring the MATLAB and Python analysis and verification code, in generating the \LaTeX{} number macros and cross-checking the reported numbers against the analysis outputs, in checking literature and citations, and in language editing of all sections. The experimental design, data acquisition, scientific decisions and final text are the work of the authors, who reviewed and verified all AI-assisted code, results and text and take full responsibility for the content of this article.

\section*{Data Availability}

The reconstruction, fitting and analysis code and the derived data are available at \url{https://github.com/qizixinge/2dvsmsi-thermometry-code}. Raw k-space data are available from the corresponding author on reasonable request.

\bibliographystyle{IEEEtran}
\bibliography{tbme}

\end{document}